# The Influence of Sulfur on the Elastic Properties of the Martian Core

Lianjie Man[1,2]*, Adrien Néri[1,3], Julien Chantel[3], Tiziana Boffa Ballaran[1], Robert Farla[4], Liang Yuan[1], Nicolas Guignot[5], Laura Henry[5], Jonathan Dolinschi[1], Fei Wang[1], Rémy Pierru[1], Hu Tang[1], Andrew King[5], Tony Yu[6], Man Xu[6], Yanbin Wang[6], Daniel J. Frost[1]

[1]Bayerisches Geoinstitut, Universität Bayreuth, Bayreuth, Germany.

[2]Now at Institute of Geochemistry and Petrology, Department of Earth and Planetary Sciences, ETH Zürich, Switzerland.

[3]Univ. Lille, CNRS, INRAE, Centrale Lille, UMR 8207 - UMET - Unité Matériaux et Transformations, F-59000 Lille, France.

[4]Deutsches Elektronen-Synchrotron DESY, Notkestr. 85, 22607 Hamburg, Germany.

[5]Synchrotron SOLEIL, L’Orme de Merisiers, Saint Aubin-BP48, 91192 Gif-sur-Yvette, France

[6]Center for Advanced Radiation Sources, The University of Chicago, Chicago, IL, 60637 USA

*Corresponding author.

Email address: lianjie.man@eaps.ethz.ch

# Abstract

Understanding the influence of light elements on the elastic properties of liquid iron at high pressures and temperatures is crucial for constraining the composition of planetary cores. In this study, a series of P-wave velocity and density measurements on Fe and Fe-S liquids were conducted at pressures up to 17.8 GPa and temperatures up to 2273 K, using ultrasonic interferometry, the Beer-Lambert method, and a combination of angular and energy-dispersive X-ray diffraction techniques. The melting phase relation of Fe-FeS and the density of solid FeS were also experimentally constrained to facilitate thermodynamic modeling. Combining these results with published thermodynamic data for Fe and FeS endmembers, we developed a self-consistent thermodynamic model of the Fe–FeS system that accounts for non-ideal mixing and reproduces both the elastic properties of Fe–S liquids and the melting phase relations up to 40 GPa. The complementary constraints imposed by the melting phase relations, densities and elastic properties strongly restrict the thermodynamic parameters, allowing the resulting model to reconcile a wide range of experimental observations and critically evaluate discrepancies among previous measurements. Our results indicate that sulfur lowers both the density and P-wave velocity of liquid Fe under Martian core conditions. To account for the inferred density deficit in the Martian core, at least 25 wt.% sulfur would be required if sulfur were the only light element. However, such high sulfur concentrations would lower the P-wave velocity of liquid Fe, making it difficult to reconcile the predicted velocities with those inferred from InSight seismic observations. This implies that other light elements, such as oxygen, carbon or hydrogen, are also required to explain the low density of the Martian core while maintaining its relatively high P-wave velocity.

# 1 Introduction

Sulfur is generally considered to be a likely dominant light element in the Martian core, with cosmochemical models estimating its content to be between 6.6 and 21.4 wt.% (Wänke and Dreibus, 1994; Lodders and Fegley, 1997; Sanloup et al., 1999; Taylor, 2013; Yoshizaki and McDonough, 2020). The enrichment of S in the Martian core is primarily supported by the observation of sulfur depletion in the Martian mantle, the fact that Mars appears more enriched in moderately volatile elements compared to Earth (e.g., Wänke, 1991), and sulfur’s highly siderophile behavior at the moderate high pressure and temperature conditions likely to have prevailed during core-mantle differentiation of Mars (e.g., Rose-Weston et al., 2009; Boujibar et al., 2014; Suer et al., 2017; Steenstra and van Westrenen, 2018; Brennan et al., 2020).

Recent geophysical observations, particularly seismic data from the InSight mission, have revealed the size of the Martian core (Stähler et al., 2021) and provided direct constraints on the P-wave velocity at the top part of the liquid core (Irving et al., 2023). Geophysical models based on seismic observations indicate that the density of the Martian core is significantly lower than that of pure liquid Fe under the same pressure and temperature conditions (Stähler et al., 2021; Irving et al., 2023; Samuel et al., 2023; Khan et al., 2023). Depending on whether a basal magma layer (BML) is considered, the most recent geophysical models imply that the Martian core may contain 9–22 wt.% light elements (Irving et al., 2023; Samuel et al., 2023; Khan et al., 2023). However, the constrained P-wave velocity at the top of the Martian core remains comparable to that of pure liquid Fe (Irving et al., 2023; Samuel et al., 2023; Khan et al., 2023), and the modeled P-wave velocity at the deep Martian core is higher than that of pure liquid Fe, with the difference increasing with depth. If the effects of light elements, including sulfur, on the density and P-wave velocity of liquid iron under high pressures and temperatures (HP-HT) are systematically constrained by experimental and theoretical studies, seismic observations of the Martian core can provide strong evidence for the core’s composition, and for Mars’ early differentiation and evolution processes.

Experimental measurements of the elastic properties of liquids under HP-HT conditions remain highly challenging and significant uncertainties and discrepancies persist. For instance, under moderately high pressures (<7 GPa), discrepancies in the reported densities of FeS liquids are as large as ~1 $g/cm^3$ (>20%) (Nishida et al., 2008; Nishida et al., 2011; Chen et al., 2014; Morard et al., 2018; Xu et al., 2021). Furthermore, at 10 GPa, the maximum excess volumes of mixing between Fe and FeS liquids have been modeled as -0.94 $cm^3/mol$ (Morard et al., 2018), -0.86 $cm^3/mol$ (Terasaki et al., 2019) and -0.49 $cm^3/mol$ (Xu et al., 2021), with each study showing different trends as pressure increases. As a result, elastic models of Fe-S liquids, based on the sparse and inconsistent data, show even greater discrepancies when extrapolated to higher pressures and temperatures, complicating the interpretation of seismic observations.

On the other hand, theoretical calculations also encounter challenges when modeling liquid Fe alloys under the P-T conditions of the Martian core. This is primarily because ab initio calculations tend to largely overestimate the density of Fe-rich alloys at lower pressures, despite showing good agreement with experimental observations at the HP-HT conditions relevant to Earth’s core (e.g., Dewaele et al., 2008; Ichikawa et al., 2014; Wagle and Steinle-Neumann, 2019) and often require pressure corrections to achieve agreement with experimental measurements (e.g., Huang et al., 2023). Consequently, different calculation methods and correction schemes can lead to significant variations in the computed elastic properties (Kuskov and Belashchenko, 2016; Morard et al., 2018; Wagle and Steinle-Neumann, 2019; Huang et al., 2023; Li et al., 2024; van Driel et al., 2025; Liu and Jing, 2025). Moreover, the large discrepancies in experimental data for Fe-S alloys further complicate the application of reliable correction schemes, especially beyond pure liquid Fe.

Due to the large uncertainties inherent in liquid property measurements, rigorous constraints can only be obtained by combining different types of measurements into a model capable of self-consistently describing the various thermodynamic, equations of state and phase equilibria observations (e.g. Dorogokupets et al., 2017). The model then needs to be evaluated against the widest possible dataset. In this study, we have used ultrasonic interferometry and several *in situ* X-ray methods, independently and simultaneously, to determine the thermodynamic properties of pure Fe and Fe-S liquids under HP-HT, including density, P-wave velocity ($V_P$), and melting phase relations. By combining experimental constraints from this study and literature, we established a thermodynamic model for the Fe-FeS system, which successfully reproduces the density and $V_P$ data of Fe-S liquids from our experiments, and at the same time, can capture the complexity of Fe-FeS mixing behavior reflected in the melting phase diagram up to 40 GPa.

## 2 Experiments

### *2.1. Starting materials*

The starting materials for the *in-situ* synchrotron X-ray high-pressure experiments consisted of Fe or Fe-FeS blocks shaped into regular cylinders and polished on both sides. Cylinders for the ultrasonic experiments were of 1.0 mm diameter and 0.6 mm high, while cylinders for X-ray absorption experiments had a 0.6 mm diameter and were 0.4 mm high. The pure Fe cylinders were made from Fe wires (99.99%) of 1 mm diameter. The Fe-FeS blocks were synthesized at 0.5–0.7 GPa and 1000 K using a piston-cylinder press and subsequently machined into the desired cylindrical shape. For further details see Supplementary Text S1.

The resulting cylinders were homogeneous mixtures of Fe and FeS, confirmed by scanning electron microscopic (SEM) analysis (Fig. S1.1). The pre-synthesis and machining steps are critical for ultrasonic and X-ray absorption measurements as they minimize porosity and reduce irregular deformation during compression.

### *2.2. HP-HT multi-anvil experiments at synchrotron beamlines*

In situ multi-anvil experiments using synchrotron-based X-ray techniques were performed at beamline P61B at PETRA III (Farla et al., 2022), beamline PSICHE at SOLEIL (Henry et al., 2022), and beamline 13IDD at the APS (Wang et al., 2009). High pressures were achieved by compressing using eight tungsten carbide (WC) cubes (F05, Fujilloy) with 26 mm edge lengths, truncated to 4 mm or 5 mm at the corners (truncated edge length, TEL). A $Cr_2O_3$-MgO octahedron with a 10 mm edge length (OEL) was used as the pressure medium with pyrophyllite gaskets, while boron-epoxy X-ray windows within gaskets were employed in experiments involving combined angle- and energy-dispersive structural analysis and refinement (CAESAR) and Beer-Lambert absorption measurements (see Sections 2.4 and 2.5). A tubular boron-doped diamond furnace was used (CVD-BDD; Changsha 3-Better Ultra-Hard Materials Co., Ltd), which provides stable heating, X-ray transparency (Shatskiy et al., 2009; Xie et al., 2020) and helps minimize irregular HP-HT deformation of the sample. The designs of the high-pressure assemblies are shown in Fig. S1.2 and S1.3. Energy-dispersive X-ray diffraction (ED-XRD) measurements of the samples and pressure markers under HP-HT conditions were collected using a Ge detector fixed at the 2-$\theta$ angles at 6 or 8 degrees. Temperatures were monitored with a type-D thermocouple, while pressures were determined using the equation of state (EOS) of the corundum (Shi et al., 2022) or solid Fe phases (Dorogokupets et al., 2017). Considering the temperature gradient within the sample, temperature fluctuations during the experiment, the fitting error of the pressure marker's unit cell volume and the accuracy of the pressure marker, the experimental uncertainty in pressure is estimated to be 0.5 GPa. The uncertainty in temperature is estimated to be within 5% of the thermocouple reading.

### *2.3. P-wave velocity measurements using ultrasonic interferometry*

A 36°-Y cut $LiNbO_3$ transducer was attached to the backside of the WC anvils to generate longitudinal waves along the axis of the cylindrical samples. The transducers were fabricated into 2.5 mm or 3 mm diameter disks from 3-inch diameter and 60 µm thick $LiNbO_3$ wafers (Yamaju Ceramics) using a picosecond pulsed laser cutter at the University of Lille. The transducer was electrically connected to an arbitrary waveform generator and digital oscilloscope through coaxial cables.

During the measurements, sinusoidal pulses with frequencies from 45 to 75 MHz were generated with the waveform generator and sent to the transducer. Acoustic pulses were then transmitted to the sample through the WC anvil and buffer rod (BR). The reflections of the acoustic waves at each interface–including the BR-sample interface and the sample-backing plate (BP) interface–were recorded by the digital oscilloscope. The travel time through the sample was analyzed using the pulse-echo overlap method (Papadakis, 1972) with the Echofinder software (Néri et al., 2024). The length of the samples under HP-HT conditions was measured using X-ray imaging, utilizing the absorption contrast between the Fe-rich samples and the BP and BR, which were made from $Al_2O_3$. Examples of a liquid longitudinal wave velocity measurement are illustrated in Fig. 1. Details on the ultrasonic interferometry system at P61B and the PSICHE beamline used in this study can be found in Néri et al. (2024). Further information about the ultrasonic interferometry system at 13IDD can be found in Jing et al. (2020).

The samples were enclosed by a tube made from either single crystal MgO or polycrystalline $Al_2O_3$ (OD/ID = 1.6 mm/ 1.0 mm) and sealed at the top and bottom with a BP and a BR, both made from dense polycrystalline $Al_2O_3$, as shown in Fig. S1.2. The melting of each sample was monitored using multiple indicators, including the appearance of a diffuse scattering signal, the disappearance of sharp XRD peaks from the solid phases and, most importantly, the disappearance of solid phases in the X-ray images (see Fig. 1a). Additionally, as shown in Fig. 1b, a significant improvement in the acoustic signal from the sample interfaces provides further evidence of melting (Chantel et al., 2018, Xu et al., 2018). Further details on the determinations of solidus and liquidus temperatures for each sample are detailed in Supplementary Text S3. We measured the $V_P$ of liquid Fe, liquid Fe with 6 wt.% S, and liquid Fe with 15 wt.% S at pressures up to 17.8 GPa and temperatures to 2273 K.

### *2.4. Liquid density measurements using the Beer-Lambert method*

We used the Beer-Lambert X-ray absorption method to evaluate the density of liquid Fe-15 wt.% S at high pressure and high temperature in a multi-anvil press at the PSICHE beamline. An $Al_2O_3$ disk, 1.2 mm in diameter and 0.25 mm thick, was used as the lid of the capsule and served as a reference material. Following the methodology described by Henry et al. (2022), a polychromator (rutile in this case) was placed downstream of the sample in the beam path, and a series of absorption profiles spanning energies from 20 to 80 keV were collected simultaneously by scanning the sample perpendicularly across the beam with a 25 μm (horizontal) ×15 μm (vertical) spot size. The density of the molten sample was determined from its X-ray absorption profiles using the Beer-Lambert law:

$$I(x) = I_0 \exp[-\mu_s \rho_s l_s(x) - \mu_{en} \rho_{en} l_{en}(x)] \tag{1}$$

where $x$ is the position along the absorption profile, $I_0$ and $I$ are the incident and transmitted beam intensities, respectively, $\mu$ is the mass absorption coefficient, $\rho$ is the density, and $l$ is the length of the beam path. The subscripts $s$ and $en$ represent sample and the surrounding assembly environment, respectively. Since the sample is cylindrical, the length of the beam path across the sample can be expressed as:

$$l_s(x) = 2\sqrt{r^2 - (x - x_0)^2} \tag{2}$$

where $r$ is the radius of the sample, and $x_0$ is the center of an absorption profile.

The absorption profiles of the $Al_2O_3$ lid were collected to subtract the assembly environment’s contribution from the sample’s absorption profile. The parameters $\mu_s\rho_s$ and $r$ were obtained by fitting the absorption profile at a given energy. The mass absorption coefficient $\mu_s$ of the sample was assumed to be the same in both the solid and liquid states at the same X-ray energy. The $\mu_s$ values at different energies were determined by fitting the pre-melting absorption profiles of the sample, with the density calculated from the unit cell volumes obtained by XRD and the bulk composition of the sample. Absorption profiles centered at 31.9, 35.6, 36.3, 40.4, 44.3, 45.1, 47.8, and 51.8 keV, which have sufficient signal-to-noise ratio, were selected for density determination (Supplementary Text S2; Fig. S2.3).

## *2.5 CAESAR measurements on liquids*

For the ultrasonic interferometry and X-ray absorption measurements of Fe-S liquids conducted at PSICHE, XRD data on the molten sample were simultaneously collected using the CAESAR technique (Wang et al., 2004; King et al., 2022), providing a further method for liquid density measurements. A series of ED-XRD spectra were collected with $2\theta$ ranging from 2.5° to 22.1° with a step of 0.2° by moving the position of the Ge detector. The CAESAR method can provide XRD data with an extended Q-range despite the limited opening angle of the multi-anvil press, while also generating a highly redundant dataset that facilitates efficient background subtraction and data reduction (Wang et al., 2004; King et al., 2022).

The scattering intensity spectra, $I(Q)$, were obtained from the 2-dimensional Energy-Angle-Intensity data using the conversion and correction procedures described in King et al. (2022).

The diffraction peaks from the $Al_2O_3$ capsules in the $I(Q)$ profile were removed using the software RPS (Boccato et al., 2022). The structure factor $S(Q)$, distribution function $F(\mathrm{r})$, and radial distribution function $g(\mathrm{r})$ were calculated using the Amorpheus software package (Boccato et al., 2022). The liquid density estimation from the XRD data follows the methodology of Morard et al. (2014), which assumes that no atoms are located at distances shorter than the first coordination shell, where $F(\mathrm{r}) = -4\pi r\rho_0$ and $g(\mathrm{r}) = 0$, for $0 < \mathrm{r} < \mathrm{r}_{min}$, with $\mathrm{r}_{min}$ being the cutoff radius. During the conversion from $I(Q)$ to $F(\mathrm{r})$ in Amorpheus, an iterative procedure is applied to minimize oscillations in the low-$r$ region to satisfy the condition $F(\mathrm{r}) = -4\pi r\rho_0$. The atomic density $\rho_0$ is determined when $F(\mathrm{r})$ shows minimal oscillations (Further details in Supplementary Text S2).

### *2.6 Chemical analysis of the recovered samples*

After the HP-HT measurements, the assemblies were recovered to ambient conditions and embedded in epoxy and sectioned and polished. The chemical compositions of the run products were quantified using a JEOL JXA-8200 electron probe microanalyzer (EPMA) at Bayerisches Geoinstitut operated at 15 kV and 15 nA. A defocused beam with a diameter of 20-30 µm was used for analyzing the quenched melt. Metallic Fe, pyrite ($FeS_2$), and periclase (MgO) were employed as standards for the quantification of Fe, S, and O, respectively.

## **3 Results**

### *3.1 Melting phase relations determined using multiple criteria*

Melting phase relations were determined to ensure that $V_P$ measurements were made on fully liquid samples and to constrain non-ideal mixing in Fe–FeS liquids (Section 4.2). Fig. 1 illustrates melting of an Fe–15 wt.% S sample in run MA231 at ~13 GPa. Partial melting at 1173 K was clearly identified by the appearance of diffuse scattering from the melt and the disappearance of sulfide diffraction peaks in the XRD pattern. These changes were accompanied by a decrease in the amplitude of acoustic reflections from the sample-backing plate interface (Fig. 1b), likely caused by attenuation associated with multiple scattering within the partially molten sample (Chantel et al., 2018; Pierru et al., 2026). However, the small melt fraction could not be resolved in the X-ray images due to limited spatial and contrast resolution. Upon further heating, solid-liquid separation became clearly visible in the X-ray images at 1273 K. The denser solid Fe phase occupied the cooler end of the capsule, whereas the less dense Fe-S liquid accumulated in the hotter central region of the assembly. At high melt fractions, sample-related acoustic reflections remained too weak to resolve reliably, likely because the lens-shaped solid–liquid interface scattered the acoustic waves. Solid Fe diffraction peaks were often absent even when the beam targeted the solid, likely because of crystal growth. At 1500 K, solid Fe was no longer visible in the X-ray images, and the sample appeared as a homogeneous liquid, indicating complete melting. A coincident sharp increase in acoustic reflection amplitudes was consistent with disappearance of the solid–liquid interface.

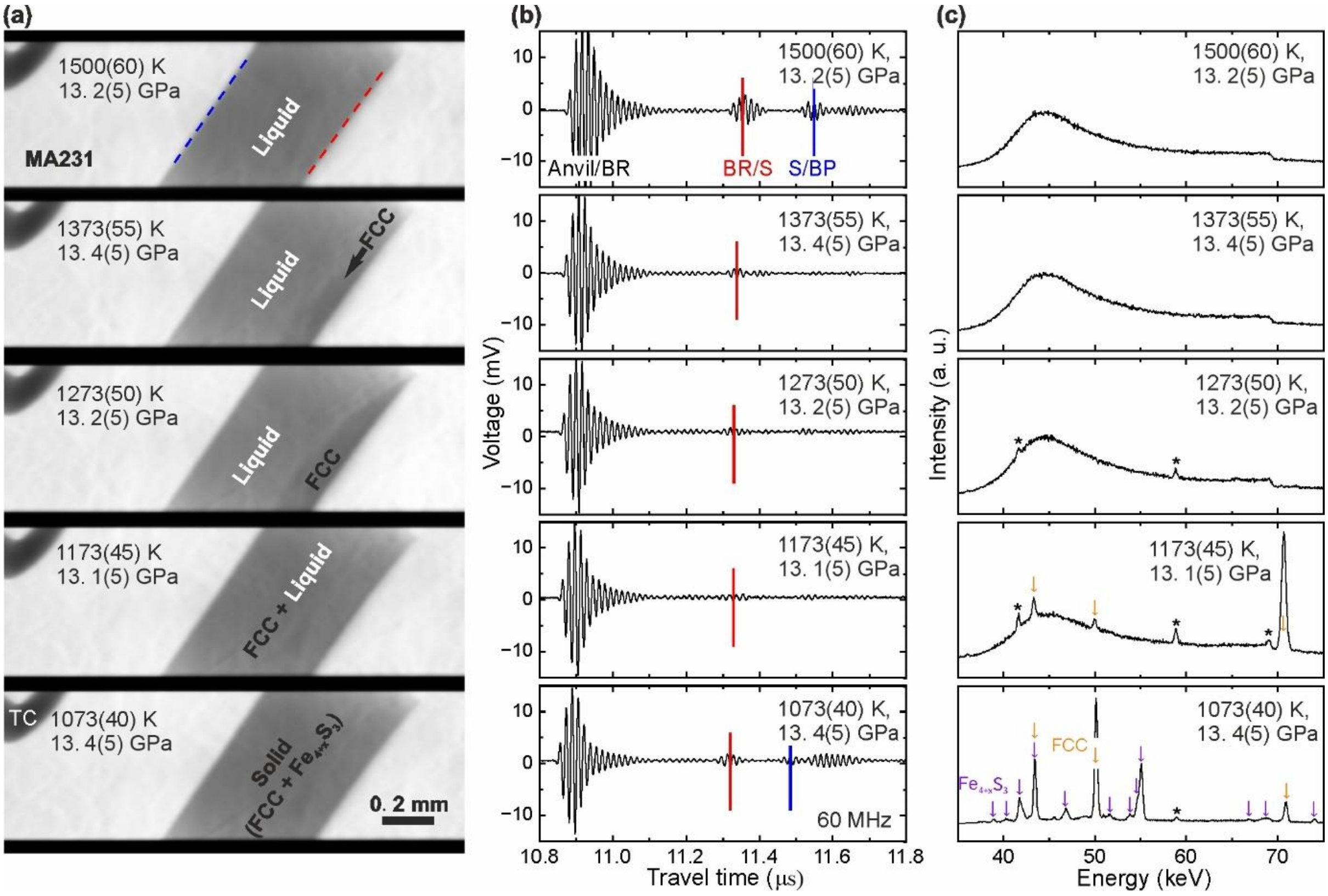

**Fig. 1.** In situ characterization of melting in an Fe-15 wt.% S sample (run MA231) at approximately 13 GPa. (a) X-ray radiographs of the sample during melting. TC denotes the thermocouple. (b) Ultrasonic interferometry signals (60 MHz) at the corresponding temperatures. BR, BP, and S denote the buffer rod, backing plate, and sample, respectively. The red and blue vertical lines mark reflections from the BR/S and S/BP interfaces, respectively. (c) ED-XRD patterns collected before and after melting. The orange and violet arrows mark diffraction peaks from FCC Fe and $Fe_{4+x}S_3$, respectively. Minor peaks from trace amounts of wüstite are marked by asterisks. Values in parentheses indicate uncertainties in the final digits of the pressure and temperature. The pre-melting state of this sample, including the unit-cell parameters of $Fe_{4+x}S_3$, was previously reported by Man et al. (2025).

Accordingly, the solidus temperature of run MA231 at 13 GPa was bracketed between 1073 K, at which FCC Fe and $Fe_{4+x}S_3$ coexisted, and 1173 K, at which FCC Fe diffraction peaks coexisted with diffuse scattering from the liquid. Accounting for the uncertainty in temperature determination (5%) and the temperature interval between measurements, we report a solidus temperature of $1123 \pm 66$ K for this run. Similarly, the liquidus temperature was bracketed between 1423 K, at which solid and liquid coexisted in the X-ray images, and 1500 K, where a single liquid was observed (Fig. 1a and Fig. S3.9e-f). The recovered sample contained 15.7 wt.% S; we therefore report a liquidus temperature of 1462 ± 71 K for Fe-15.7 wt.% S at 13 GPa. As illustrated in Fig.1, relying solely on XRD can substantially underestimate the liquidus temperature of incongruently melting samples; combining X-ray imaging and ultrasonic interferometry provides a more reliable determination (Fig. 1). The melting criteria are discussed in detail in Supplementary Text S3. Solidus and liquidus temperatures are given in Table 1.

## *3.2 Elastic properties of Fe-S liquids under high pressure*

The measured densities and $V_P$ of liquid Fe and Fe-S alloys are summarized in Table 2. The uncertainties in the determined $V_P$ are estimated to range between 2% and 4%, primarily due to uncertainties in the sample length, as the samples tend to undergo slight deformation after melting. In the pressure range investigated (up to 17.8 GPa), the addition of sulfur decreases the P-wave velocities of liquid Fe, with this effect diminishing as pressure increases. The influence of temperature on the $V_P$ of liquid Fe and Fe-S alloys falls within the measurement uncertainties with the limited experimental temperature range. The $V_P$ of pure liquid Fe measured up to 14.3 GPa in this study is consistent, within uncertainty (2 - 4%), with previous ultrasonic interferometry studies (Jing et al., 2014; Nishida et al., 2016; Nishida et al., 2020) and inelastic X-ray scattering (IXS) measurements (Kuwayama et al., 2020).

The structure factors and radial distribution functions of Fe–15 wt.% S liquid obtained using the CAESAR method are presented in the Supplementary Text S2, together with details on the Beer-Lambert absorption method. The densities obtained using the two methods are in good agreement, yielding 5.8(3) and 5.9(1) $g/cm^3$, respectively, for Fe–15 wt.% S liquid at 4.8 GPa and 1873 K. This agreement supports the reliability of the XRD-derived densities despite their relatively large uncertainties.

## *3.3 Density of solid FeS phases under high pressure*

For sulfur-bearing samples, the P-V-T relationships of the solid FeS IV and FeS V phases were measured to constrain thermodynamic properties of liquid FeS from the melting relations. The volume data for the solid FeS phases are listed in Supplementary Tables S2 and S3 and plotted in Fig. 2b at selected temperatures. No detectable volume discontinuity was observed during the phase transition between FeS IV and FeS V, consistent with this being a second-order phase transition (Fei et al., 1995; Kusaba et al., 1998; Urakawa et al., 2004). The anomalous compression behavior in the pressure range of 4–12 GPa, previously proposed as a gradual spin transition of iron (Fei et al., 1995; Kusaba et al., 1998; Urakawa et al., 2004), was confirmed in our measurements (Fig. 2b and Fig. S4.2). The P-V-T relations of FeS IV and FeS V are in good agreement with previous data and can, therefore, be combined into a comprehensive dataset for modeling the equations of state of solid FeS phases.

### *3.4 Chemical compositions of the recovered samples*

The chemical compositions of the recovered samples for liquid $V_P$ and density measurements are reported in Supplementary Table S4, except for runs BT699 and MA234, where the melt escaped at the end of the measurements. In addition to Fe and S, less than 0.6 wt.% of O was detected in the recovered samples, probably due to slight oxidation of the starting Fe powders. This amount of O is sufficiently small that it is neglected in the following discussion. The measured S concentrations differ by less than 1 wt.% compared to the starting materials, indicating that the samples remained effectively encapsulated during the in-situ measurements. We assume that the composition of BT699 was also the same as the starting material, i.e., pure Fe. Backscattered electron images of the successfully recovered samples are shown in Fig. S1.4.

**Table 1** Melting temperatures of Fe-S samples.

| | **Solidus**[§] | | | | | | | **Liquidus**[§] | | | | | | |
|---|---|---|---|---|---|---|---|---|---|---|---|---|---|---|
| **Run No.** | P (GPa) | Lower limit (K) | Upper limit (K) | Solidus T (K) | EMF correction (K) | Subsolidus phases[‡] | Method | P (GPa) | Lower limit (K) | Upper limit (K) | Liquidus T (K) | EMF correction (K) | Liquidus phase | Method |
| **Fe-15 wt.% S** | | | | | | | | | | | | | | |
| MA229 | 7.9 | 1173 | 1273 | 1223(69) | 20 | FCC, FeS V | XRD | 7.5 | 1573 | 1673 | 1623(84) | 31 | FCC | X-ray imaging, ultrasonic |
| MA230 | 11.5 | 1073 | 1173 | 1123(66) | 23 | FCC, FeS V | XRD | - | - | - | - | - | - | - |
| MA231#1 | 13.1 | 1073 | 1173 | 1123(66) | 25 | FCC, $Fe_{4+x}S_3$ | XRD | 13.2 | 1423 | 1500 | 1462(71) | 38 | FCC | X-ray imaging, ultrasonic |
| MA231#2 | 10.4 | 1073 | 1173 | 1123(66) | 21 | FCC, FeS V | XRD | 12.3 | 1430 | 1500 | 1465(69) | 37 | FCC | X-ray imaging, ultrasonic |
| MA233#1 | 14.4 | 1077 | 1163 | 1120(60) | 26 | FCC, $Fe_{4+x}S_3$ | XRD | 14.4 | 1523 | 1573 | 1548(68) | 45 | FCC | X-ray imaging, ultrasonic |
| MA233#2 | 9.5 | 1073 | 1173 | 1123(66) | 20 | FCC, FeS V | XRD | 12.8 | 1527 | 1573 | 1550(68) | 42 | FCC | X-ray imaging, ultrasonic |
| MA236 | 4.1 | 1173 | 1273 | 1223(69) | 12 | FCC, FeS V | XRD | 4.8 | 1573 | 1773 | 1673(122) | 23 | FCC | X-ray imaging, ultrasonic |
| T2833 | 18 | 1173 | 1233 | 1203(55) | 34 | FCC, $Fe_3S$ | XRD | 17.8 | 1400 | 1473 | 1437(69) | 43 | FCC | ultrasonic |
| **Fe-6 wt.% S** | | | | | | | | | | | | | | |
| MA234 | 14.1 | 1073 | 1173 | 1123(66) | 26 | FCC, $Fe_{4+x}S_3$ | XRD | - | - | - | - | - | - | - |
| MA235 | 7.1 | 1173 | 1273 | 1223(69) | 18 | FCC, FeS V | XRD | 7.3 | 1773 | 1873 | 1823(92) | 37 | FCC | ultrasonic |
| **Fe** | | | | | | | | | | | | | | |
| BT657#1 | 8.2 | 1973 | 2123 | 2048(116) | 50 | - | XRD, ultrasonic | | | | | | | |
| BT657#2 | 14.3 | 2023 | 2173 | 2098(118) | 76 | - | XRD, ultrasonic | | | | | | | |
| BT699 | 4.1 | 1803 | 1873 | 1838(86) | 23 | - | XRD, ultrasonic | | | | | | | |
| T2830 | 10 | 2023 | 2073 | 2048(92) | 57 | - | XRD, ultrasonic | | | | | | | |

[†]The reported pressures were calculated using the EOS of corundum from Shi et al. (2022), with an estimated uncertainty of ±0.5 GPa. Temperature uncertainties are 5% of the thermocouple readings.

[¶]For the solidus, the lower and upper limits refer to the highest temperature at which only subsolidus phases were observed and the lowest temperature at which melt was detected, respectively; for the liquidus, they refer to the highest temperature at which coexisting solid and liquid phases were observed and the lowest temperature at which the sample was fully molten, respectively. The solidus and liquidus temperatures of pure Fe are equal.

[§] The reported temperatures are based on type-D thermocouple readings without correction for the pressure effect on the EMF. Possible high-pressure corrections, estimated by extrapolating the empirical polynomial of Nishihara et al. (2020), are also listed. The numbers shall be added to the TC reading if the corrections are applicable.

*Numbers in parentheses indicate the uncertainties in the last digit.

[‡]The listed subsolidus phases are those observed at the highest temperature below the solidus. The subsolidus phase assemblage of run MA233-1 was previously reported by Man et al. (2025)

**Table 2** $V_P$ and density of Fe-S Liquids.

| **Run No.**[†] | S (wt.%) EPMA | P[¶] (GPa) | TC reading (K) | EMF correction (K) [§] | $V_P$ (km/s) | Density ($g/cm^3$) | Method[‡] |
|---|---|---|---|---|---|---|---|
| **Fe** | | | | | | | |
| BT657 | 0 | 8.2(5) | 2123(93) | 53 | 4.37(9) | - | Ultrasonic |
| | | 7.6(5) | 2223(98) | 55 | 4.30(9) | - | Ultrasonic |
| | | 14.3(5) | 2173(95)* | 81 | 4.72(9) | - | Ultrasonic |
| | | 14.3(5) | 2273(100)* | 88 | 4.74(9) | - | Ultrasonic |
| BT699 | - | 4.1(5) | 1873(80) | 25 | 4.09(8) | - | Ultrasonic |
| T2830 | 0 | 10.0(5) | 2073(90) | 59 | 4.43(16) | - | Ultrasonic |
| **Fe-6 wt.% S** | | | | | | | |
| MA235 | 5.2(2) | 7.3(5) | 1873(80) | 39 | 4.03(8) | 6.6(3) | Ultrasonic, XRD |
| **Fe-15 wt.% S** | | | | | | | |
| MA229 | 15.3(2) | 7.6(5) | 1673(60) | 33 | 3.85(8) | 5.9(3) | Ultrasonic, XRD |
| | | 7.9(5) | 1873(80) | 41 | 3.85(8) | | Ultrasonic |
| | | 8.0(5) | 1913(82) | 43 | | 5.8(3) | XRD |
| | | 6.7(5) | 2023(88) | 42 | 3.82(16) | - | Ultrasonic |
| MA231 | 15.7(1) | 13.4(5) | 1490(60) | 40 | 4.34(9) | 6.5(3) | Ultrasonic, XRD |
| | | 13.1(5) | 1573(65) | 43 | 4.33(9) | 6.4(3) | Ultrasonic, XRD |
| | | 12.9(5) | 1773(75) | 53 | 4.33(9) | - | Ultrasonic |
| | | 12.5(5) | 1523(63) | 40 | 4.33(9) | 6.4(3) | Ultrasonic, XRD |
| MA233 | 14.0(1) | 14.5(5) | 1600(66) | 50 | 4.42(9) | 6.7(3) | Ultrasonic, XRD |
| | | 13.9(5) | 1680(70) | 50 | 4.41(9) | 6.7(3) | Ultrasonic, XRD |
| | | 13.8(5) | 1773(75) | 55 | 4.40(9) | - | Ultrasonic |
| | | 14.0(5) | 1873(80) | 61 | 4.36(9) | - | Ultrasonic |
| | | 13.9(5) | 1973(85) | 67 | 4.34(9) | - | Ultrasonic |
| | | 12.8(5) | 1573(65) | 43 | 4.26(9) | 6.6(3) | Ultrasonic, XRD |
| MA236 | 15.2(2) | 4.8(5) | 1773(75) | 26 | - | 5.8(3) | XRD |
| | | 4.8(5) | 1873(80) | 28 | - | 5.8(3) | XRD |
| | | 4.8(5) | 1873(80) | 28 | - | 5.9(1) | Beer-Lambert |
| T2833 | 14.1(1) | 17.8(5) | 1473(60) | 47 | 4.63(9) | - | Ultrasonic |
| | | 17.5(5) | 1600(66) | 53 | 4.61(9) | - | Ultrasonic |

[†]Run numbers marked with BT, T, and MA refer to multi-anvil experiments conducted at beamline P61B (DESY), beamline 13IDD (APS), and beamline PSICHE (SOLEIL), respectively.

[¶]The reported pressures were calculated using the EOS of corundum from Shi et al. (2022). The differences between the pressures calculated using the EOS from Shi et al. (2022) and those from Néri et al. (2024) are within 0.2 GPa.

[§]Temperature corrections for the readings of type-D thermocouples at high pressures estimated based on the empirical polynomial extrapolation from Nishihara et al. (2020). The numbers shall be added to the TC reading if the corrections are applicable.

*TC failed in the second heating cycle of run BT657 and the temperatures were estimated based on the power-temperature relation established below 1773 K in the same heating cycle.

[‡]$V_P$ values were measured using ultrasonic interferometry, while densities were determined via XRD or the Beer-Lambert method. Numbers in parentheses indicate the uncertainties in the last digit.

# 4 Thermodynamic modeling of Fe-FeS liquids

To systematically describe the effect of S on the elastic properties of Fe-rich liquids and reliably extrapolate the experimental results to the conditions covering the entire Martian core, we have developed a thermodynamic model based on Fe and FeS endmembers. We adopted the Fe endmember model of Dorogokupets et al. (2017), which is constrained by a broad range of thermodynamic observations and is consistent with the melting temperature and $V_P$ of liquid Fe measured in this study (Fig. 3, 4), as well as recent density and $V_P$ measurements (Kuwayama et al., 2020). The FeS liquid endmember model and Fe–FeS mixing properties were evaluated in this study.

## *4.1 Endmember properties of liquid FeS*

Published measurements of liquid density at high pressures show substantial uncertainties and discrepancies of up to 1 $g/cm^3$ owing to the inherent challenges of these measurements (e.g., Nishida et al., 2011; Chen et al., 2014; Morard et al., 2018; Xu et al., 2021). In contrast, density measurements of solid FeS phases (Fei et al., 1995; Kusaba et al., 1998; Urakawa et al., 2004) are mutually consistent and agree well with our results. The melting curve provides a valuable independent constraint on liquid properties because equality of the solid and liquid Gibbs free energies links them to the better-constrained thermodynamic properties of the solid. We therefore fitted the liquid FeS endmember model using the Gibbs free energy model of solid FeS, the melting curve and ambient-pressure calorimetric and liquid density data. High-pressure liquid density and $V_P$ measurements from the literature were reserved for independent validation. The models employ the thermodynamically consistent framework of Stixrude and Lithgow-Bertelloni (2005, 2011, 2024), summarized in Supplementary Text S4.1.

For solid FeS the thermodynamic properties were fitted to ambient pressure calorimetric and thermal expansion data (Evans et al., 2010 and references therein). For the density of FeS IV and FeS V under high pressure, data from Fei et al. (1995), Kusaba et al. (1998), and Urakawa et al. (2004), along with data collected in this study, were used. The transition between FeS IV and FeS V is described using a tricritical Landau model, and the gradual spin transition of Fe in FeS (Urakawa et al., 2004) is treated as the mixing of high-spin and low-spin FeS end members. More details on the thermodynamic model for solid FeS are provided in Supplementary Text S4.2. While a spin transition of Fe may also occur in liquid FeS, the mixing of high-spin and low-spin states is expected to be significantly broadened, as seen for solid FeS phase at the high temperatures (see Fig. S4.2). Therefore, in this study, the liquid FeS endmember is modeled as a single phase. We adopt the liquid FeS density at 1 bar from Kaiura and Toguri (1979) and the heat capacity from Chase (1998). The FeS melting curve measured up to 43 GPa by Boehler (1992), which is consistent with the melting data of Xu et al. (2021) and Edmund et al. (2024), is used to constrain the high-pressure properties of the liquid FeS endmember by equating its Gibbs free energy with that of solid FeS and employing a weighted least-squares refinement. There is correlation between the bulk modulus and the Debye temperature when using only the FeS melting curve. However, during refinement against the Fe-FeS phase relations, further constraints on the Debye temperature are obtained, as described later.

The fitted parameters of the thermodynamic models for the solid and liquid phases and their uncertainties are given in Table 3, and comparisons with experimental observations are shown in Fig. 2. The density of solid FeS exhibits complex behavior due to the temperature-dependent second-order transition between FeS IV and FeS V and an Fe spin transition, which causes the density to increase sharply with pressure at low temperatures but to increase over a progressively broader pressure range as temperature increases. These effects are well described by the thermodynamic model, with the pressure and sharpness of the high-spin to low-spin transition of Fe in FeS at room temperature also matching the Fe K $\beta$ emission line data collected by Rueff et al. (1999) (Fig 2, S4.2). The modeled volume increase upon melting of FeS is 6.86% at 1 bar and 3.0–3.6% over the plausible pressure range of the Martian core (20–40 GPa). Over the same pressure range, this increase is slightly larger than that of pure Fe (2.0–2.5%; Dorogokupets et al., 2017) and smaller than that of $Fe_3S$ (3.6–4.7%; Thompson et al., 2022).

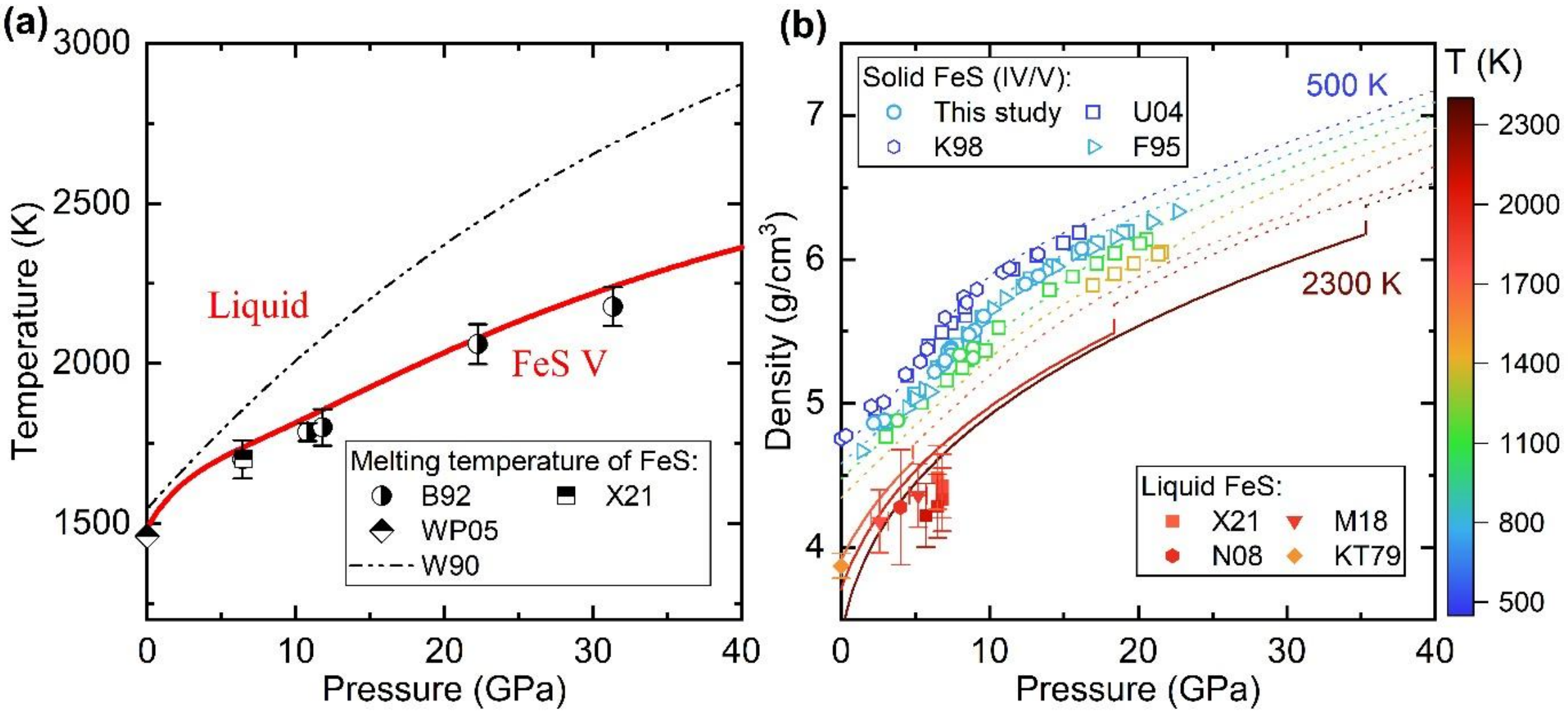

**Fig 2.** Melting curves and densities of FeS. (a) The red melting curve of FeS is determined using the thermodynamic model developed in this study and compared with high-pressure melting point data from B92 (Boehler, 1992) and ambient pressure data from WP05 (Waldner and Pelton, 2005). Upper limit of the melting temperature from X21 (Xu et al., 2021) is shown, along with the W90 (Williams and Jeanloz, 1990) melting curve. (b) Equations of state for solid and liquid FeS. The solid and dashed lines indicate the densities of liquid and solid phases derived from the thermodynamic model, from 500 K to 2300 K in 300 K increments. Experimental data for solid FeS phases are from this study, as well as from U04 (Urakawa et al., 2004), K98 (Kusaba et al., 1998), and F95 (Fei et al., 1995). Liquid-phase data are from X21 (Xu et al., 2021), M18 (Morard et al., 2018), N08 (Nishida et al., 2008), and KT79 (Kaiura and Toguri, 1979). The color bar indicates the temperatures of the symbols and curves.

**Table 3.** Thermodynamic parameters of FeS phases refined in this study.

| **Phase** | $\boldsymbol{V_0}$ | $\boldsymbol{K_{T0}}$ | $\boldsymbol{K'_T}$ | $\boldsymbol{F_0}$ | $\boldsymbol{\theta_0}$ | $\boldsymbol{\gamma_0}$ | $\boldsymbol{q}$ | **n** | $\boldsymbol{T_0}$ | $\boldsymbol{V_D}$ | $\boldsymbol{S_D}$ | $\boldsymbol{T_{c0}}$ |
| --- | --- | --- | --- | --- | --- | --- | --- | --- | --- | --- | --- | --- |
| | ($cm^3$ $mol^{-1}$) | (GPa) | | (kJ $mol^{-1}$) | (K) | | | | (K) | ($cm^3$ $mol^{-1}$) | (J $mol^{-1}$ $K^{-1}$) | (K) |
| FeS V-HS | 18.4(1) | 85(1) | 4.7 | -120 | 312(2) | 2.30(2) | 1.01 | 2 | 298 | 0.41(9) | 11.0(2) | 565 |
| FeS V-LS | 16.0(1) | 104(2) | 4.0 | -108.6 | 360(3) | 1.50(8) | 1.00 | 2 | 298 | 0.41(9) | 11.0(2) | 565 |
| Liquid FeS | 21.8(2) | 22(1) | 6.08 | -269.9 | 140(1) | 1.15(5) | 1.30 | 2 | 1470 | - | - | - |

$V_0$: Volume at reference conditions; $K_{T0}$: Isothermal bulk modulus at reference conditions; $K'_T$: Pressure derivative of isothermal bulk modulus; $F_0$: Reference value of Helmholtz free energy; $\theta_0$: Debye temperature at reference state; $\gamma_0$: Grüneisen parameter at reference state; $q$: Volume dependency parameter for the Grüneisen parameter; n: the number of atoms in the chemical formula; $T_0$:Reference temperature; $V_D$: Maximum excess volume of Landau transition; $S_D$: Maximum excess entropy of Landau transition; $T_{c0}$: Critical temperature of Landau transition at ambient pressure. The equations for the thermodynamic expressions are summarized in Supplementary Text S4.

### *4.2 Excess properties of mixing and Fe-FeS melting phase diagram*

With the established endmember Fe and FeS models, we can further examine the non-ideal mixing behavior of Fe-FeS liquids. At given P-T conditions, the molar volume of the liquid solution can be expressed as:

$$V = x_{\mathrm{Fe}} V_{Fe}^{L} + x_{\mathrm{FeS}} V_{FeS}^{L} + V_{ex} \tag{3}$$

where $V_{Fe}^{L}$ and $V_{FeS}^{L}$ are the molar volumes of pure liquid Fe and FeS, respectively, and $V_{ex}$ is the excess volume of mixing, which describes the departure from ideal, volume-additive mixing. This departure determines how mixing affects liquid density and, through its pressure dependence, the bulk modulus.

Determining $V_{ex}$ directly from XRD measurements is difficult because its magnitude is comparable to the uncertainties in liquid volume measurements. Published $V_{ex}$ estimates for Fe–FeS liquids range from -0.49 to -0.94 $cm^3$/mol (Morard et al., 2018; Terasaki et al., 2019; Xu et al., 2021), which is very close to quoted volume uncertainties of 4 % (e.g., Morard et al., 2018), although the scatter among published XRD volumes often exceeds this uncertainty. X-ray absorption measurements using the Beer–Lambert method can, in principle, achieve a precision better than 2%, but available Fe–S data, including ours, are restricted to pressures below 6 GPa and differ by more than their reported uncertainties (see Supplementary Excel Table).

However, $V_{ex}$ and its pressure dependence can be potentially constrained more accurately through the pressure dependence of the excess Gibbs free energy of mixing, $G_{ex}$, inferred from the Fe–FeS melting phase relations (Fig. 3). The Gibbs free energy of the Fe-FeS liquid solution is expressed as:

$$\begin{gathered} G(P,T) = x_{Fe} G_{Fe}^{L}(P,T) + x_{FeS} G_{FeS}^{L}(P,T) \\ + x_{Fe} RT ln(x_{Fe}) + x_{FeS} RT ln(x_{FeS}) + G_{ex}(P,T) \end{gathered} \tag{4}$$

where $G_{Fe}^{L}(P,T)$ and $G_{FeS}^{L}(P,T)$ are the molar Gibbs free energies of pure liquid Fe and FeS, respectively, and $G_{ex}(P,T)$ is the excess molar Gibbs free energy of mixing. The mole fractions of the two components, $x_{Fe}$ and $x_{FeS}$, satisfy $x_{Fe} + x_{FeS} = 1$, and $R$ is the gas constant. Using the thermodynamic models for the solid and liquid endmembers, the $G_{ex}(P,T)$ term can be systematically evaluated from the liquidus melting curves in the Fe-FeS melting phase diagrams. This is done by equating the chemical potentials for the liquid Fe and FeS components to those of the respective coexisting solid phases. We use asymmetric Margules equations to describe the nonideal mixing behavior of Fe-FeS liquid,

$$G_{ex}(P,T) = x_{Fe}x_{Fes}(x_{Fe}W_{\mathrm{FeS-Fe}} + x_{FeS}W_{\mathrm{Fe-FeS}}) \tag{5}$$

where $W_{\mathrm{Fe-FeS}}$ and $W_{\mathrm{FeS-Fe}}$ are interaction parameters. Their pressure and temperature dependence is modeled using the expression adopted by Frost et al. (2026) for the Fe–FeO system, which allows a smooth change of $G_{ex}$ with pressure, without encountering minima:

$$W(P,T) = (aT + b)\exp(-cP) + d \tag{6}$$

where (a–d) are fitting parameters. The pressure dependence of nonideal mixing behavior is directly related to the excess volume of mixing, $V_{ex}$, through the relation:

$$V_{ex}(P,T,x_{FeS}) = \left(\frac{\partial G_{ex}}{\partial P}\right)_{T,x} \tag{7}$$

We constrained $G_{ex}$ at each pressure using the Fe–FeS melting phase relations for liquids coexisting with solid Fe or FeS (Fig. 3). These data extend to ~40 GPa (Supplementary Excel Table), allowing us to constrain $V_{ex}$ and its pressure dependence. Compositional ranges with intermediate sulfide liquidus phases above approximately 14 GPa were excluded as we lack thermodynamic data for solid $Fe_{4+x}S_3$, $Fe_3S$, $Fe_2S$, and $Fe_{12}S_7$ (Fei et al., 1997; Fei et al., 2000; Zurkowski et al., 2022; Man et al., 2025; Sakai and Hirose, 2026). Our $V_P$ measurements were also included in the fitting, while published measurements (Nishida et al., 2016, 2020; Jing et al., 2014) were reserved for independent comparison. The interaction parameters were determined using a least-squares refinement, during which it became apparent that the Fe–FeS phase relations could only be reproduced over a narrower range of liquid FeS endmember Debye temperatures than that constrained by fitting the FeS melting curve alone. In a final refinement, the equation of state parameters of the FeS liquid endmember and the interaction parameters were refined simultaneously. The resulting parameter values are listed in Table S5.

The model reproduces the Fe-rich and FeS-rich liquidus curves over a broad pressure range (Fig. 3), but not the anomalous curvature reported for S-poor liquids mainly at 14 GPa (Chen et al., 2008; Pease and Li, 2022). Further experiments are needed to distinguish whether this arises from some additional non-ideal mixing or from experimental uncertainties and oxygen contamination, which can depress liquidus temperatures (Tsuno et al., 2011). The discrepancy is clearest below 10 wt.% S near 14 GPa and is unlikely to substantially affect the model elsewhere.

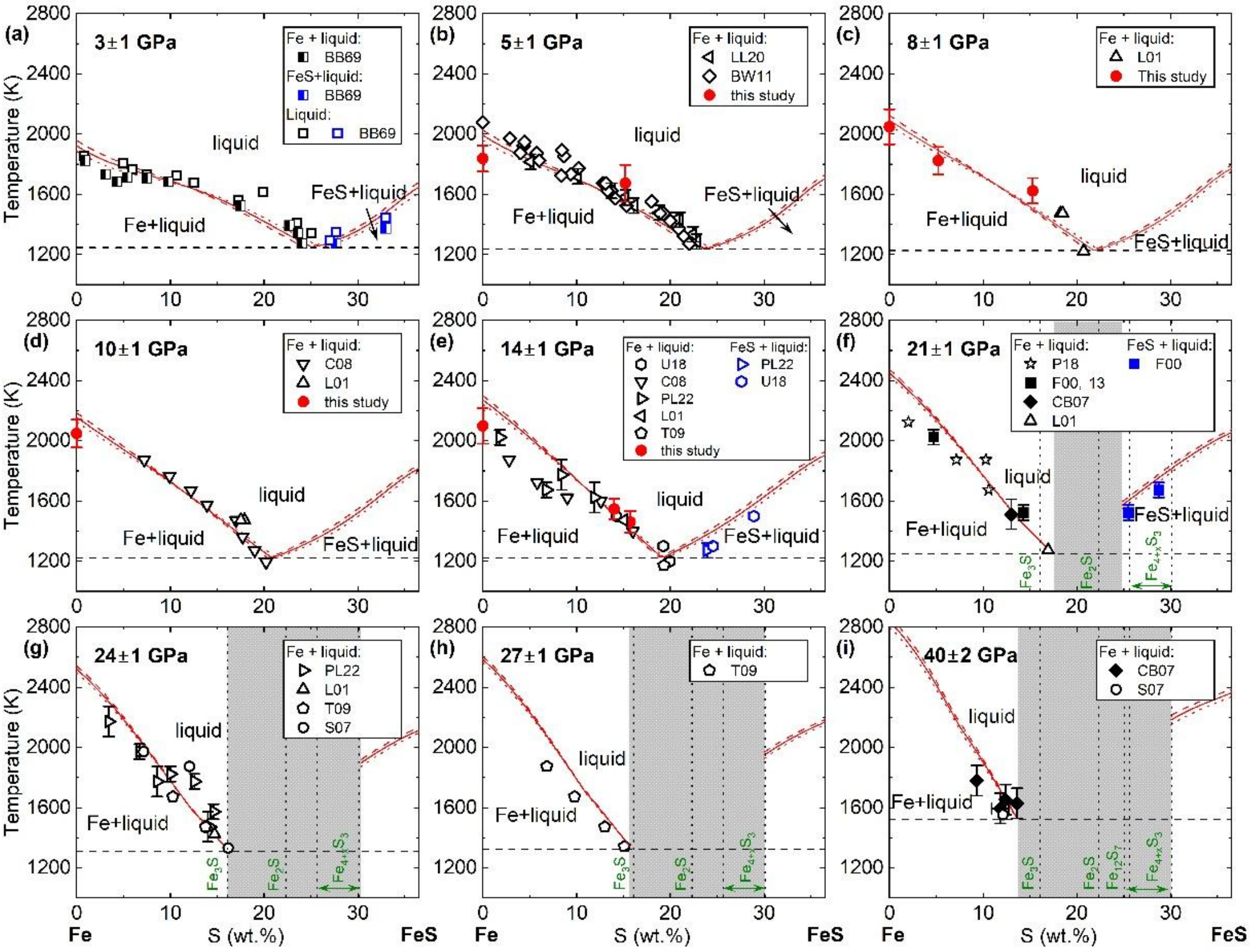

**Fig 3.** Melting phase relations in the Fe–FeS system at high pressures. Panels (a–i) compare the model with experimental data at pressures ranging from 3 to 40 GPa, with the pressure ranges for individual panels indicated in each figure. Red solid curves show the modeled liquidus curves at the central pressure of each interval; dotted and dashed curves show those at the lower and upper pressure bounds, respectively. Red circles indicate results from this study with Fe as the liquidus phase. Black and blue symbols indicate published data for liquids equilibrated with solid Fe and FeS, respectively. Reference abbreviations are BB69: Brett and Bell (1969); LL20: Liu and Li (2020); BW11: Buono and Walker (2011); L01: Li et al. (2001); C08: Chen et al. (2008); U18: Urakawa et al. (2018); P18: Pommier et al. (2018); PL22: Pease and Li (2022); T09: Tsuno and Ohtani (2009); F00: Fei et al. (2000); F13: Fei (2013); CB07: Chudinovskikh and Boehler (2007); and S07: Stewart et al. (2007). The compositions plotted for BB69 are those of the starting materials, whereas all other compositions correspond to the liquid phase in the recovered samples. Shaded regions indicate compositional ranges in which intermediate sulfides are likely to be the liquidus phases, which are not included in the present model.

### *4.3 Elasticity of Fe-FeS solutions*

The agreement between the resulting model and the experimental results from this study is shown in Fig. 4. The model reproduces the observed decrease in the influence of S on the $V_P$ of liquid Fe with increasing pressure, with the $V_P$ of Fe–15 wt.% S approaching that of pure liquid Fe near 20 GPa. This behavior reflects the greater compressibility of liquid FeS relative to liquid Fe, the competing effects of nonideal mixing on the $K_S$ and density and differences in experimental temperatures between the different liquid compositions. The modeled $V_P$ curves in Fig. 4b are evaluated at 200 K above the liquidus temperature of each composition (Fig. 4c), resulting in a temperature approximately 1000 K higher for pure Fe than for Fe–15 wt.% S. The decrease in $V_p$ with increasing temperature therefore also contributes to the convergence observed experimentally and reproduced by the model.

The largest negative excess volume of mixing predicted by our Fe–FeS model is -0.33 $cm^3$/mol at ~10 GPa and 2000 K, decreasing slightly in magnitude to -0.30 $cm^3$/mol by 40 GPa and 2000 K (Fig. 5). This is closest to the previous estimate of -0.49 $cm^3$/mol by Xu et al. (2021), but considerably smaller in magnitude than the estimates of -0.86 and -0.94 $cm^3$/mol reported by Terasaki et al. (2019) and Morard et al. (2018), respectively. The increase in $K_S$ due to nonideal mixing outweighs the effect on the density, resulting in an overall positive effect on $V_P$. The curvature in the predicted $V_P$ below approximately 10 GPa reflects the nonlinear pressure dependence of $W_{Fe–FeS}$ required to fit the melting phase relations.

The thermodynamic model is constrained by a large and diverse dataset, including calorimetric measurements, solid and liquid equations of state, melting phase relations and liquid P-wave velocities. These complementary constraints strongly restrict the possible combinations of thermodynamic parameters, and the resulting model reproduces most of the available experimental observations across the Fe–FeS system. Comparisons with published measurements, including those not used in the refinement, are presented in Supplementary Text S5.

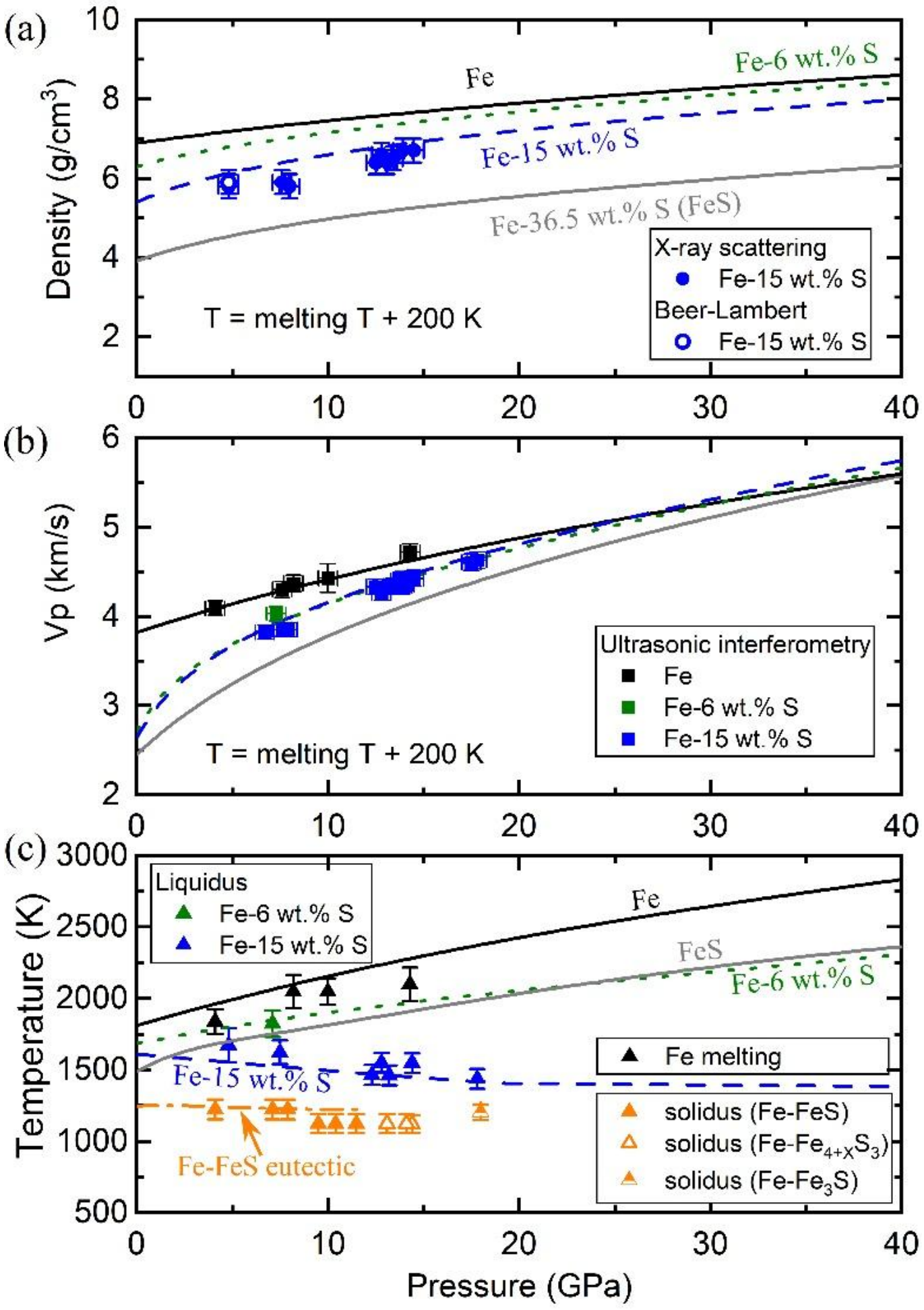

**Fig. 4.** Densities (a), P-wave velocities (b), and liquidus temperatures (c) of Fe–FeS liquids. Black, green, and blue symbols indicate experimental data from this study for Fe, Fe–6 wt.% S and Fe–15 wt.% S, respectively. Curves in panels (a) and (b) show model predictions for density and P-wave velocity, respectively, evaluated at 200 K above the liquidus temperature of each composition shown in panel (c). Panel (c) shows liquidus temperatures for the compositions indicated. Filled, open, and half-filled orange triangles indicate solidus temperatures for Fe + FeS, Fe + $Fe_{4+x}S_3$, and Fe + $Fe_3S$ assemblages, respectively. Curves show the corresponding temperatures calculated from the thermodynamic model.

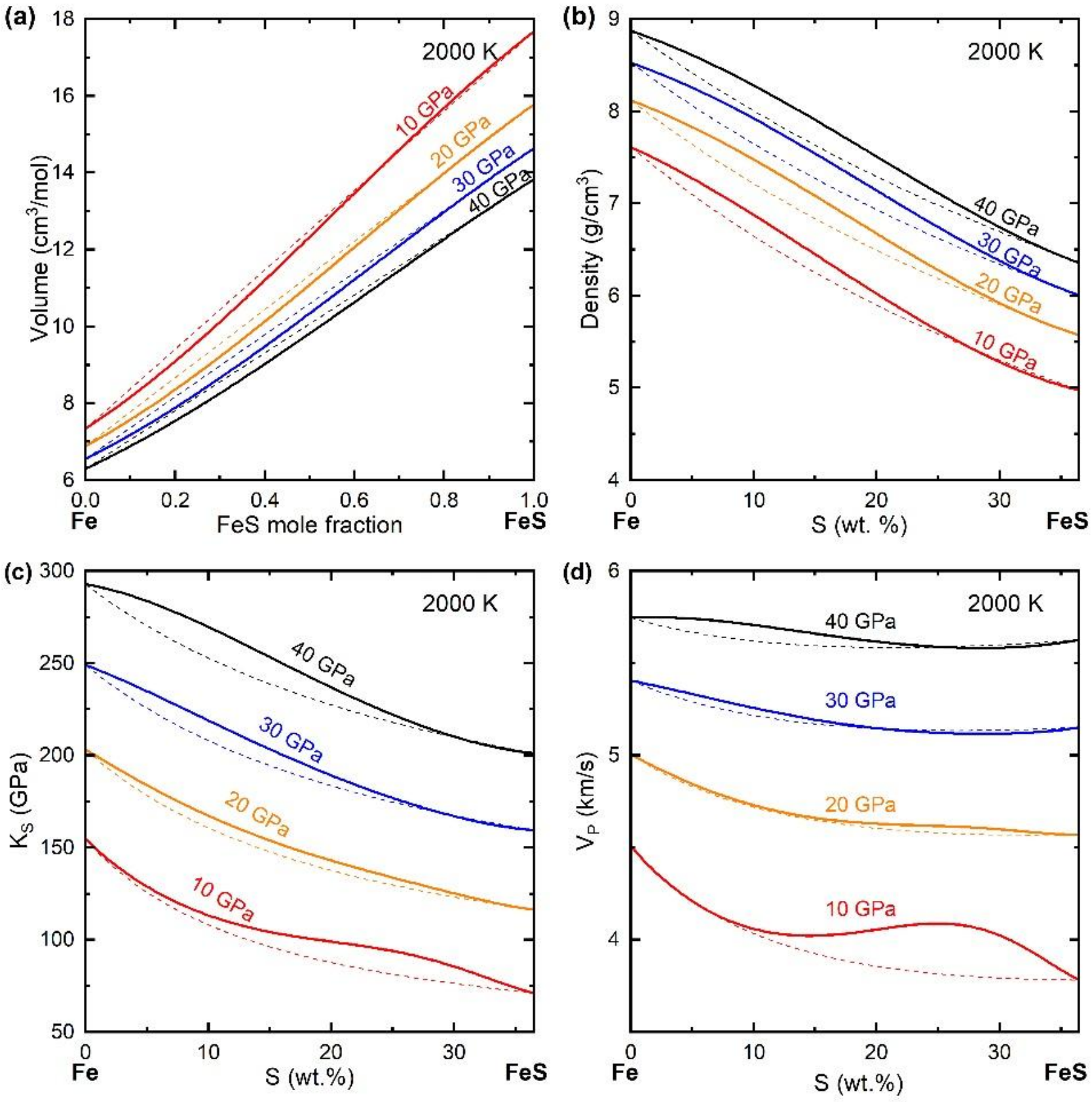

**Fig. 5.** Mixing behavior of Fe–FeS liquids at 10–40 GPa and 2000 K. Panels (a–d) show the molar volume, density, adiabatic bulk modulus ($K_S$), and P-wave velocity ($V_P$), respectively. Solid curves show predictions from the solution model developed in this study, and dashed curves indicate ideal mixing.

### *4.4 Comparison with previous elasticity models*

We compare our model with previous thermodynamic models and ab initio calculations at 19 GPa and 2100 K and at 35 GPa and 2400 K, representing conditions near the top and base of the Martian core, respectively (Fig. 6). For density, our predictions agree closely with the ab initio results of Liu and Jing (2025), differing by less than 0.1 g/cm$^3$ at 19 GPa and 0.15 g/cm$^3$ at 35 GPa. The Fe–$Fe_3S$ model of Thompson et al. (2022), which extends to approximately 16 wt.% S, predicts densities about 0.3 g/cm$^3$ higher than ours at both pressures. The ab initio results of Huang et al. (2023) and van Driel et al. (2025) show greater pressure-dependent differences: at 19 GPa, they predict densities approximately 0.3 g/cm$^3$ lower and higher than ours, respectively, decreasing to approximately 0.2 and 0.15 g/cm$^3$ at 35 GPa. The largest discrepancies are with the Fe–FeS model used by Irving et al., (2023) and Samuel et al. (2023), which predicts densities approximately 0.3 $g/cm^3$ lower than ours at 19 GPa and 0.5 $g/cm^3$ lower at 35 GPa.

For $V_P$, our predictions agree particularly well with those of Thompson et al. (2022), who employed a similar thermodynamic approach but restricted their model to the Fe–$Fe_3S$ compositional range (0–16 wt.% S). The differences are less than 0.07 km/s at 19 GPa and 0.15 km/s at 35 GPa, with the larger discrepancy at higher pressure mainly reflecting the different Fe endmember models adopted. In contrast, the model used by Irving et al. (2023) and Samuel et al. (2023) predicts almost no effect of S on $V_P$ at 19 GPa and a substantial increase at 35 GPa, reaching approximately 5.9 km/s at 20 wt.% S. The ab initio velocity predictions also differ substantially from one another and from our model, potentially reflecting the sensitivity of $V_P$ to the pressure corrections applied in these calculations.

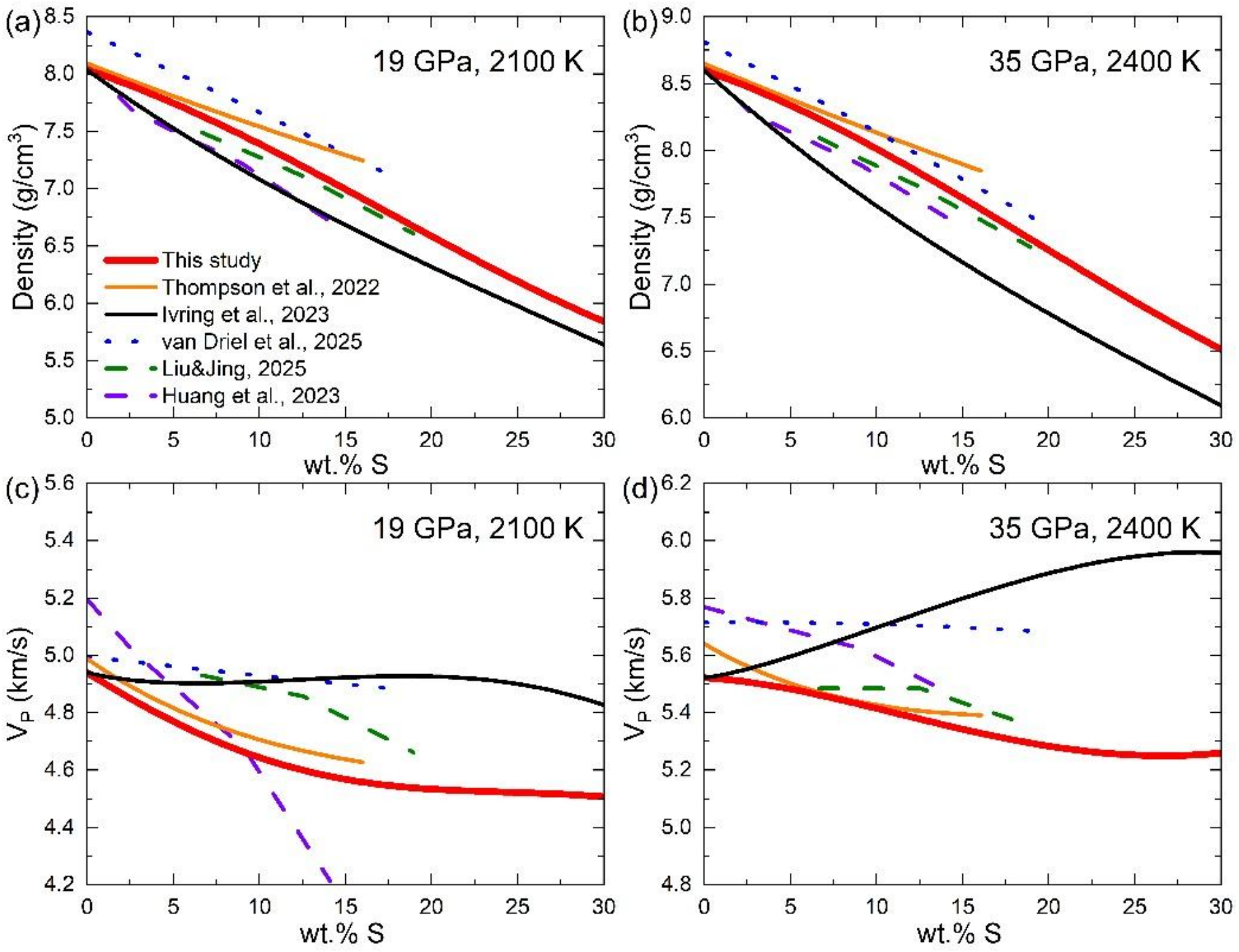

Fig. 6. Effect of S on the density and $V_P$ of Fe–S liquids. Panels (a) and (b) compare density predictions at 19 GPa and 2100 K, and at 35 GPa and 2400 K, respectively. Panels (c) and (d) show the corresponding comparisons for $V_P$. Solid red curves show predictions from the thermodynamic model developed in this study. Solid orange curves indicate the $Fe$-$Fe_3S$ thermodynamic model of Thompson et al. (2022), and solid black curves show the Fe–FeS thermodynamic model used to interpret the Martian seismic models of Irving et al. (2023) and Samuel et al. (2023). Blue dotted curves show predictions from the thermodynamic model based on ab initio calculations by van Driel et al. (2025). Purple and green dashed lines show results from ab initio calculations by Huang et al. (2023) and Liu and Jing (2025), respectively.

## 5 Implications for the composition of the Martian core

Using the newly derived thermodynamic model for the Fe-FeS system, we can place constraints on the composition of the Martian core based on its density and P-wave velocity that have been evaluated using data from the InSight lander (Stähler et al., 2021; Irving et al., 2023; Samuel et al., 2023; Khan et al., 2023). Fig. 7 compares the modeled density and P-wave velocity of liquid Fe-S alloys along hypothetical adiabatic temperature profiles with estimates based on InSight observations. We consider scenarios with a basal magma layer (Samuel et al., 2023; Khan et al., 2023) and without one (Irving et al., 2023; Samuel et al., 2023).

Assuming sulfur is the only light element alloyed with Fe in the Martian core, approximately 30 wt.% S would be required to account for recently proposed core densities that consider no BML (Samuel et al., 2023; Irving et al., 2023). In contrast, approximately 25 wt.% S would be needed to explain the density deficit in the Martian core models of Khan et al. (2023) and Samuel et al. (2023), where a BML is considered.

To put these possible core concentrations into context, they can be compared with cosmochemical estimates for the availability of S in the materials from which Mars is likely to have formed. Mars has often been considered to have a hereditary relationship to ordinary or enstatite chondrites, based on oxygen isotopes (Lodders and Fegley, 1997; Sanloup et al., 1999). If we assume that Mars formed only from ordinary chondrites (either H, L or LL), and all S partitioned into the core and none was lost due to volatility, then the core would contain approximately 10 wt. % S (Wasson and Kallemeyn 1988). If it were made from enstatite chondrites, on the other hand, the core would contain either 16 wt. % S (EL) or 27 wt. % S (EH), with the latter being comparable to that expected for CI chondrites. Consequently, models based on Mars being formed from mixtures of these meteorites propose core S contents in the range of 10 – 16 wt % (Lodders and Fegley, 1997; Sanloup et al., 1999). For concentrations of S in the Martian core to be more than 20 wt. % would require it to have formed mainly from EH or CI type materials and for virtually no S to have been lost due to incomplete condensation or evaporative processes. However, Mars is clearly depleted in elements with similar volatilities to S but which remained lithophile, and a recent estimate based on the trends of such elements in SNC meteorites, concluded that there should be < 7 wt. % S in the core (Yoshizaki and McDonough, 2020). In summary, sulfur contents of 25–30 wt.%, as required to match the inferred Martian core density if sulfur is the only light element, lie at the margins of cosmochemical plausibility, regardless of whether a basal magma layer (BML) is present.

However, a further argument against S being the only light element is that a pure Fe-S Martian core cannot simultaneously match both the density and $V_P$ constraints from the InSight models, either with or without a BML. As shown in Fig. 7c and d, the high sulfur concentrations required to match the density of the core, decrease the P-wave velocity. This is inconsistent with the P-wave velocities inferred from InSight seismic observations, which exceed those predicted for pure liquid Fe under Martian core conditions. Although our thermodynamic model shows that the P-wave velocity of Fe-S liquid tends to converge with pure liquid Fe in the deeper Martian core, the velocity-lowering effect of sulfur remains significant, particularly in the upper part of the core. The comparison between the Fe-FeS thermodynamic model and the trends for the Martian core based on InSight measurements therefore highlights the need to consider additional light elements alongside sulfur, which could stiffen Fe-rich alloys and increase the P-wave velocity under Martian core conditions.

The Martian core likely also contains oxygen, in a concentration largely established during initial core–mantle equilibration and depending strongly on temperature and the compositions of the metal and silicate liquids. Previous core formation models predict oxygen contents in the range 1 to 4 wt.% (Gendre et al., 2022; Tsuno et al., 2011). The presence of oxygen would reduce the sulfur content required to account for the Martian core density deficit. Using the Fe–FeO model of Frost et al. (2026) and neglecting possible excess volume contributions from interactions between the FeO and FeS components, we estimate that 4 wt.% O would reduce the required S contents to 18 and 19 wt.% for the core density deficits inferred by Khan et al. (2023) and Samuel et al. (2023), respectively. These sulfur contents are closer to the upper end of the cosmochemically plausible range.

Hydrogen and carbon have also been proposed as potential light elements in the Martian core (e.g., Gudkova and Zharkov, 2004; Yoshizaki and McDonough, 2020; Khan et al., 2022). The effects of hydrogen on the elastic properties of liquid Fe under high pressure remain largely unknown due to experimental challenges. However, since the melting curve of FeH is relatively flat at pressures below 20 GPa (Sakamaki et al., 2009), suggesting similar density and compressibility between solid and liquid FeH based on the Clausius–Clapeyron relation, we can qualitatively estimate hydrogen's effect on liquid Fe using experimental results from FeHx solids. The addition of hydrogen increases the P-wave velocity of solid Fe (e.g., Thompson et al., 2018) while significantly reducing its density. Thus, incorporating hydrogen into the Martian core could potentially raise the P-wave velocity while decreasing core density. The incorporation of carbon (C) has also been shown to significantly increase the sound velocity of liquid Fe under Martian core conditions, as demonstrated in previous experiments (Nakajima et al., 2015). Therefore, the combined incorporation of S and C into the Martian core presents another promising solution for explaining seismic observations of the Martian core. However, the simultaneous incorporation of large amounts of H and C may be limited, as hydrogen reduces the solubility of carbon in liquid Fe (Hirose et al., 2019).

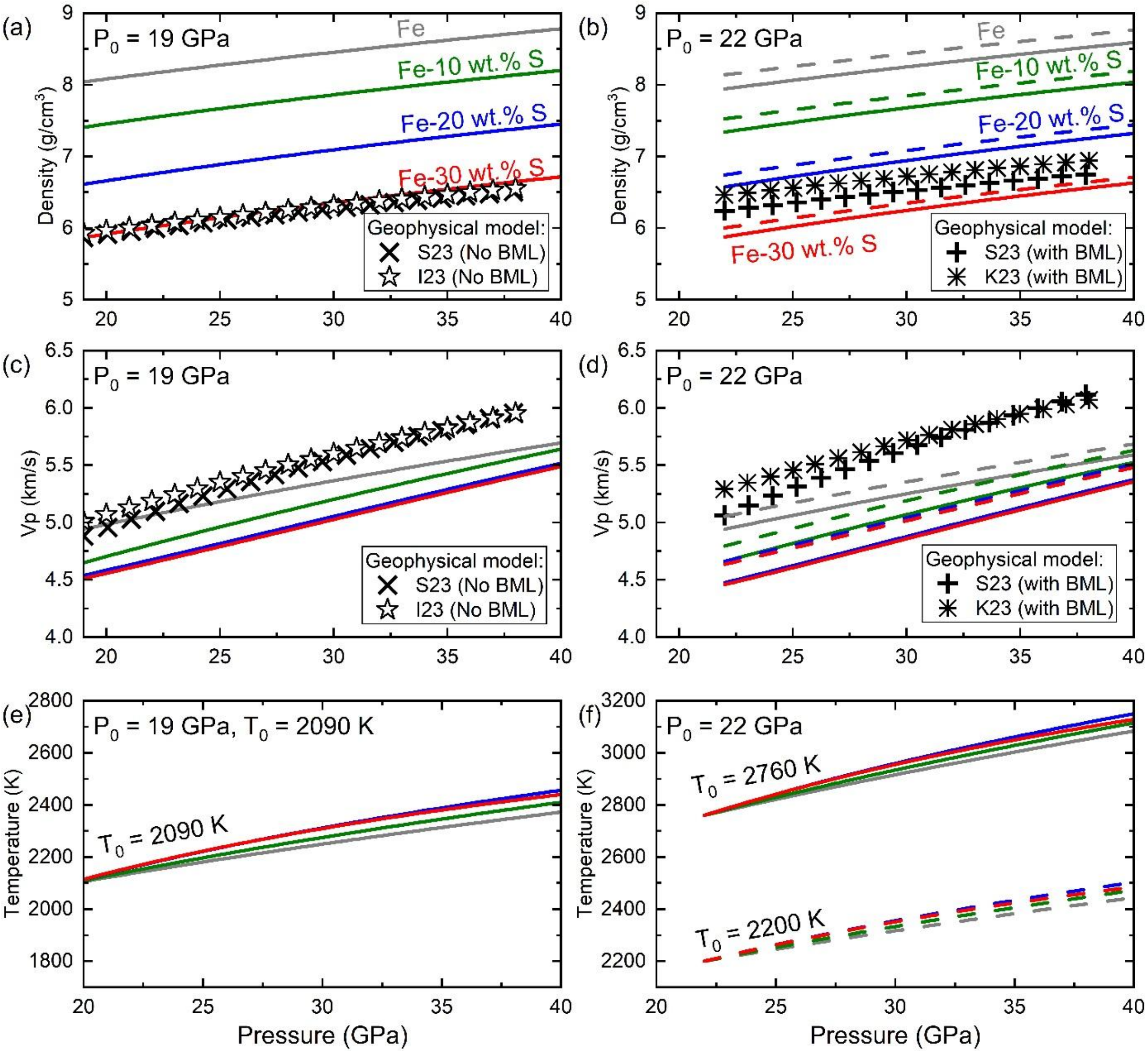

**Fig. 7**. Comparison between the adiabatic properties of Fe-S liquids calculated from the thermodynamic model developed in this study (solid and dashed curves), with models for Martian core properties that employ InSight measurements. Panels (a), (c), and (e) show density, longitudinal velocity, and temperature profiles calculated using a reference CMB temperature of 2090 K at 19 GPa, compared with profiles that employ InSight measurements but assume no basal magma layer (BML) at the Martian core-mantle boundary (S23: Samuel et al., 2023; I23: Irving et al. 2023). Panels (b), (d), and (f) show the corresponding profiles referenced to 22 GPa and 2200 K (dashed curves) or 2760 K (solid curves), compared with the models of Samuel et al. (2023) (S23) and Khan et al. (2023) (K23), respectively, both of which include a BML. The grey, green, blue, and red curves indicate compositions of pure Fe, Fe with 10 wt.% S, Fe with 20 wt.% S, and Fe with 30 wt.% S, respectively.

Using a thermodynamic model of the Fe–S–O–C–H system, Irving et al. (2023) proposed that the geophysical observations could be satisfied by a core containing approximately 15 wt.% S, 3 wt.% O, 1 wt.% C, and 0.5 wt.% H. Incorporating a basal molten silicate layer, as in Samuel et al. (2023), increases the inferred core density and consequently reduces the required S, O, and H contents. Nevertheless, their preferred model still requires approximately 1 wt.% C to reproduce the high $V_P$ inferred for the Martian core. Our model predicts a weaker density reduction due to S than the Fe–FeS model adopted by Irving et al. (2023) and Samuel et al. (2023). It also predicts that S decreases $V_P$, whereas their model predicts little influence near the top of the core and an increase in $V_P$ at greater pressures. Replacing the original Fe–FeS model with ours in the geophysical inversions could therefore favour higher C/S ratios, with additional C helping to offset the sulfur-induced reduction in $V_P$. By contrast, the compositional interpretation of Khan et al. (2023) relies on the ab initio thermoelastic properties of Fe alloys calculated by Huang et al. (2023), which predict a stronger reduction in $V_P$ with increasing S content than our model. When both density and $V_P$ constraints are applied, adopting our description of Fe–S mixing could reduce the amount of C needed to compensate for this velocity reduction, potentially improving consistency with cosmochemical constraints. These possible compositional shifts would need to be quantified through new inversions.

The possible existence of a Martian inner core has recently been proposed on experimental grounds (Yokoo and Hirose, 2024; Man et al., 2025) and suggested by seismic constraints (Bi et al., 2025). Candidate inner-core phases include iron carbides (Yokoo and Hirose, 2024), iron sulfides (Man et al., 2025; Sakai and Hirose, 2026), and wüstite (Yokoo and Hirose, 2024; Bi et al., 2025). A light-element-enriched inner core would challenge current compositional models of the Martian core. More importantly, if its existence is confirmed, identifying whether it consists of an iron sulfide or FeO would impose important thermodynamic constraints on core composition, because equilibrium with the solid phase would constrain the activities of S or O in the coexisting liquid. Although these considerations lie beyond the scope of this study, the present model provides a basis for developing a self-consistent thermodynamic description of the Fe–S–O system and, ultimately, the Fe–S–O–C–H system. Such a model would simultaneously constrain the phase equilibria governing inner-core crystallization and the elastic properties of the coexisting liquid outer core.

## Data statement

The data supporting the key findings of this study are provided in the main text and the supplementary materials. Additional data can be made available on request.

## Acknowledgments

The authors thank S. Urakawa for kindly providing the original FeS volume data from Urakawa et al. (2004). We are grateful to R. Njul, A. Rother, S. Übelhack, and H. Fischer for their help with sample preparation. We thank D. Krauße for assistance with EPMA measurements. We appreciate S. Linhardt and G. Bauer for maintaining the ultrasonic system at BGI. This research was supported by DFG grant FR1555/11. We acknowledge DESY (Hamburg, Germany), a member of the Helmholtz Association HGF, for the provision of experimental facilities. Parts of this research were carried out at PETRA III and we would like to thank S. Bhat, S. Ma, and S. Sonntag for assistance in using beamline P61B. The beamline LVP instrument Aster-15 is funded by the ErUM-Pro programme (grants no.: 05K16WC2 & 05K13WC2) of the German Federal Ministry of Research, Technology and Space (BMFTR). Beamtime at P61B was allocated for proposals I-20211112 and I-20220375. We acknowledge the beamline PSICHE at SOLEIL for providing beamtime and resources for the CAESAR, Beer-Lambert, and ultrasonic measurements. The beamtime at PSICHE was allocated for proposals 20220713 and 20211352. Portions of this work were performed at GeoSoilEnviroCARS (The University of Chicago, Sector 13), Advanced Photon Source, Argonne National Laboratory. GeoSoilEnviroCARS is supported by the National Science Foundation – Earth Sciences via SEES: Synchrotron Earth and Environmental Science (EAR –2223273). This research used resources of the Advanced Photon Source, a U.S. Department of Energy (DOE) Office of Science User Facility operated for the DOE Office of Science by Argonne National Laboratory under Contract No. DE-AC02-06CH11357.